\documentclass[11pt,a4paper,onecolumn]{article}
\usepackage[margin=25mm]{geometry}
\usepackage[numbers,sort&compress]{natbib}
\usepackage{graphics} 
\usepackage{epsfig} 
\usepackage{mathptmx} 
\usepackage{times} 
\usepackage{amsthm}
\usepackage{amssymb, amsmath, mathrsfs}
\usepackage{epstopdf} 
\usepackage{thmtools}
\usepackage{subeqnarray}
\newcommand{\norm}[1]{\left\lVert#1\right\rVert}
\DeclareMathOperator{\rank}{rank} %
\DeclareMathOperator{\diag}{diag} %
\DeclareMathOperator{\tr}{tr} %
\DeclareMathOperator{\E}{E} %
\DeclareMathOperator{\im}{Im} %
\DeclareMathOperator{\re}{Re} %
\newcommand{\R}{\mathbb{R}}
\newcommand{\C}{\mathbb{C}}
\newcommand{\Hn}{\mathbb{H}_n}
\newcommand{\Sn}{\mathbb{S}_n}
\newcommand{\UR}{\mathcal{U}_{\R}}
\newcommand{\Min}{\operatorname{Min}}
\DeclareMathOperator{\ran}{ran}
\newcommand{\ii}{\mathrm{i}}

\usepackage{calc,pifont} 
\theoremstyle{definition}
\newtheorem{thm}{Theorem}

\newtheorem{rmk}{Remark}

\newtheorem{coro}{Corollary}

\allowdisplaybreaks

\begin{document}

\title{Minimal real symmetric majorants of Hermitian matrices
with applications to Gaussian quantum states}

\author{Shan Ma\\[4pt]
\small School of Automation, Central South University,
Changsha 410083, China\\
\small\texttt{shanma.adfa@gmail.com}}

\date{}
\maketitle

\begin{abstract}
In this paper, we consider the common majorants of two Hermitian matrices with the additional requirement that the common majorants be real symmetric. We provide a necessary and sufficient condition for such a common real symmetric majorant to be minimal. Based on this condition, we show how all the minimal common majorants can be parametrized and give a finite procedure for constructing them. As an application of the developed results, we study Gaussian quantum states with positive partial transpose (PPT). We obtain an explicit parametrization of all minimally PPT covariance matrices and show that such a matrix and its partial transpose have the same even number of symplectic eigenvalues greater than one.
\end{abstract}

\section{Introduction}

An important problem in matrix analysis is to
determine the common upper bounds of two Hermitian
matrices. Specifically, let $A$ and $B$ be two
$n\times n$ Hermitian matrices. A Hermitian matrix
$X$ is called a common majorant of $A$ and $B$ if
both $X-A$ and $X-B$ are positive semidefinite.
Unlike the scalar case, a least common majorant
does not exist in general. There may
exist many minimal common majorants, each of
which does not majorize any other common majorant
distinct from itself.

The problem of determining all the minimal common
majorants of two Hermitian matrices was studied
by Ando \cite{A93:asm}. Using an operation on
positive semidefinite matrices known as parallel
addition, Ando established a necessary and
sufficient condition for a common majorant to be
minimal and showed that all the minimal common
majorants can be parametrized by a matrix of
norm less than one. Related characterizations and parametrizations of
minimal upper bounds and maximal lower bounds
in the L\"owner order have been investigated in
\cite{S17:thesis,GS17:cdc,HJPW26:arxiv}.

In this paper, we consider the same problem
with the additional requirement that the common
majorants be real symmetric. We then study the minimal elements in the set of real symmetric
common majorants. To the best of our knowledge, a systematic study of
the problem of determining minimal real symmetric common majorants of two arbitrary
Hermitian matrices has not yet been reported. The motivation for studying
this problem comes from Gaussian quantum
information. It is known that a Gaussian quantum state of a
bosonic system is completely described by its
mean vector and covariance matrix
\cite{weedbrook12:rmp,BV05:rmp}. The mean vector is irrelevant to entanglement and PPT properties, since it can be shifted by local phase-space displacements. All correlation information relevant to these properties is contained in the covariance matrix. 
The covariance matrix is a real symmetric matrix
satisfying a Hermitian matrix inequality that
expresses the uncertainty relations.
For a bipartite Gaussian state, the positivity
of the partial transpose (PPT) is a convenient way to study the entanglement of a Gaussian state. PPT can be expressed
as another Hermitian matrix inequality involving
the covariance matrix
\cite{S00:prl,WW01:prl,LSA18:njp}.
Thus, the study of Gaussian states with positive
partial transpose naturally leads to the problem
of determining real symmetric common majorants
of two Hermitian matrices. The minimal elements
of this set, known as minimally PPT covariance
matrices, play an important role in the study
of Gaussian bound entanglement
\cite{WW01:prl,MWJZ19:pra,MXGS20:qip}.

This paper follows the research line of our previous work
\cite{MXZX25:qCCL} by considering the minimal real
symmetric common majorants of two arbitrary
Hermitian matrices. We derive several equivalent
conditions for minimality and use them to
parametrize all the minimal common majorants.
We also present a finite procedure for
constructing a minimal common majorant from
any given real symmetric common majorant.
As an application to Gaussian quantum states,
we recover the minimality criterion of Werner
and Wolf \cite{WW01:prl} as a special case of
our result and obtain an explicit
parametrization of all minimally PPT covariance
matrices. Furthermore, we show that a minimally
PPT covariance matrix and its partial transpose
have the same number of symplectic eigenvalues
greater than one and that this number is even.

\section{Minimal real symmetric majorants of Hermitian matrices}\label{section-criterion}
Let $\Hn$ and $\Sn$ denote the spaces of $n\times n$ Hermitian and real symmetric matrices, respectively. For Hermitian matrices, $A\succeq B$ (respectively, $A\succ B$) means that $A-B$ is positive semidefinite (respectively, positive definite). Given $A,B\in\Hn$, let
\begin{align}
 \UR(A,B)=\{X\in\Sn:X\succeq A,\ X\succeq B\}.
\end{align}
 A matrix $X\in\UR(A,B)$ is called minimal if $Y\in\UR(A,B)$ and $Y\preceq X$ imply $Y=X$~\cite{BV04:book}. We denote the set of minimal elements by $\Min\UR(A,B)$. In this paper, kernels and ranges are taken over $\C$ unless otherwise specified. $\Gamma^{\top}$, $\Gamma^{*}$ and $\Gamma^{\dagger}$ denote the transpose, the complex conjugate transpose and the Moore--Penrose inverse of a matrix $\Gamma$, respectively, and $\bar{\Gamma}$ denotes complex conjugation of $\Gamma$. Hence we have $\Gamma^{*}=(\bar{\Gamma})^{\top}$.  

For two positive semidefinite matrices $P,Q$, the parallel sum is defined as \cite{A93:asm,AD69:JMAA}
\begin{align}
 P:Q=P-P(P+Q)^{\dagger} P.
\end{align}
We recall that $0\preceq P:Q=Q:P\preceq P,Q$ and
\begin{align}
 \ran(P:Q)=\ran P\cap\ran Q.
 \label{eq-parrange}
\end{align}
If $P\succeq0$, a nonzero vector $v$ satisfies $P\succeq\epsilon vv^{*}$ for some $\epsilon>0$ if and only if $v\in\ran P$. 

Let $X\in\UR(A,B)$ and let
\begin{align} \label{eq-PQ}
 P=X-A,\qquad Q=X-B.
\end{align}
Since $X$ is real, it also majorizes $\bar{A}$ and $\bar{B}$.  For a complex subspace $\mathcal N$, let $\mathcal R(\mathcal N)=\{\re z:z\in\mathcal N\}$.

\begin{thm}\label{thm-direct}
Let $X\in\UR(A,B)$ and let $\Pi_P=I-PP^{\dagger}$ and $\Pi_Q=I-QQ^{\dagger}$. The following conditions are equivalent:
\begin{enumerate}
 \item $X\in\Min\UR(A,B)$;
 \item $\ran P\cap\ran Q\cap\R^n=\{0\}$;
 \item $\mathcal R(\ker P)+\mathcal R(\ker Q)=\R^n$;
 \item $(P:\bar{P}):(Q:\bar{Q})=0$;
 \item $\re(\Pi_P+\Pi_Q)\succ0$.
\end{enumerate}
In particular, a common majorant $X$ is minimal if and only if
\begin{align}
 2I-\re\big(PP^{\dagger}+QQ^{\dagger}\big)\succ0.
 \label{eq-projectorcriterion}
\end{align}
\end{thm}
\begin{proof}
If $X$ is not minimal, there is a nonzero real positive semidefinite matrix $D$ such that $D\preceq P,Q$ according to \eqref{eq-PQ}. A real eigenvector of $D$ corresponding to a positive eigenvalue lies in $\ran P\cap\ran Q$. Conversely, if a nonzero real vector $v$ belongs to this intersection, then $X-\epsilon vv^{\top}$ belongs to $\UR(A,B)$ for sufficiently small $\epsilon>0$. This proves the equivalence of conditions 1 and 2.

For a real vector $v$, orthogonality to a complex vector $z$ is equivalent to orthogonality to both $\re z$ and $\im z$. As $\ran P=(\ker P)^\perp$ and similarly for $Q$, the real orthogonal complement of $\mathcal R(\ker P)+\mathcal R(\ker Q)$ is $\ran P\cap\ran Q\cap\R^n$. Thus conditions 2 and 3 are equivalent.

By \eqref{eq-parrange}, the range of $(P:\bar{P}):(Q:\bar{Q})$ is $\ran P\cap\ran\bar{P}\cap\ran Q\cap\ran\bar{Q}$. This subspace is invariant under complex conjugation, so it is nonzero if and only if it contains a nonzero real vector. Its real vectors are precisely those in $\ran P\cap\ran Q\cap\R^n$. This establishes condition 4.

Finally, $\Pi_P$ and $\Pi_Q$ are the orthogonal projections onto $\ker P$ and $\ker Q$. For any $v\in\R^n$,
\begin{align}
 v^{\top}\re(\Pi_P+\Pi_Q)v=\norm{\Pi_Pv}^2+\norm{\Pi_Qv}^2.
\end{align}
The right-hand side vanishes precisely on $\ran P\cap\ran Q\cap\R^n$. This proves condition 5 and \eqref{eq-projectorcriterion}.
\end{proof}

\begin{rmk}
Theorem~\ref{thm-direct} gives a simple parametrization
of the minimal elements when $A=B$. To see this,
write $A=R+\ii S$, where $R$ is real symmetric and
$S$ is real skew-symmetric. Since $X$ is real, the
inequality $X\succeq A$ is equivalent to
\[
D\succeq\ii S,\qquad D\succeq-\ii S,
\]
where $D=X-R$. Note that the two positive semidefinite
matrices $D-\ii S$ and $D+\ii S$ are complex
conjugates of each other. Thus, the intersection
of their ranges is invariant under complex
conjugation. It follows from condition~2 of
Theorem~\ref{thm-direct} that $X$ is minimal if and only if
\[
\ran(D-\ii S)\cap\ran(D+\ii S)=\{0\}.
\]

Suppose that $S\ne0$ and let
\[
S=L\Omega_rL^{\top},\qquad
\Omega_r=\bigoplus_{j=1}^{r}
\begin{bmatrix}0&1\\-1&0\end{bmatrix},
\]
where $2r=\rank S$ and $L$ is a real matrix of full
column rank. For a minimal $D$, we have
$\ran D=\ran S$. Indeed, $D\succeq\pm\ii S$ implies
$\ker D\subseteq\ker S$. Conversely, for $x\in\ker S$,
\[
(D-\ii S)x=(D+\ii S)x=Dx,
\]
so the above range condition gives $Dx=0$. Hence $D$
can be uniquely written as $D=LD_0L^{\top}$, where
$D_0\succ0$. Since $L$ has full column rank,
the range condition reduces to
$\ran(D_0-\ii\Omega_r)\cap\ran(D_0+\ii\Omega_r)=\{0\}$,
with $D_0\succeq\pm\ii\Omega_r$. By Ando's
characterization \cite{A93:asm}, this is equivalent to
\[
D_0\Omega_rD_0=\Omega_r.
\]
Equivalently, $\Omega_r D_0\Omega_r^{-1}=D_0^{-1}$.
Taking the matrix logarithm with $M=\log D_0$ gives
$M\Omega_r+\Omega_rM=0$; the converse follows by
exponentiation.
Therefore, all the minimal elements of $\UR(A,A)$
are given by
\begin{equation} \label{eq-single}
\begin{aligned}
X &= R+L\exp(M)L^\top,\\
M &\in\mathbb{S}_{2r},\qquad
M\Omega_r+\Omega_r M=0.
\end{aligned}
\end{equation}
For $S=0$, the unique least element is $R$.
\end{rmk}

\section{Parametrization of the minimal elements}\label{section-param}
For a minimal $X$, let $\Pi_A,\Pi_B$ be the orthogonal projections onto $\ker(X-A),\ker(X-B)$. Since $X\Pi_A=A\Pi_A$ and $X\Pi_B=B\Pi_B$, taking the real part of their sum gives
\begin{align}
 X=\re(A\Pi_A+B\Pi_B)\,[\re(\Pi_A+\Pi_B)]^{-1}.
 \label{eq-reconstruction}
\end{align}

\begin{thm}\label{thm-subspaces}
Let $A,B\in\Hn$. A matrix $X$ is a minimal element
of $\UR(A,B)$ if and only if it admits the
representation
\begin{equation}
X=\re(A\Pi_A+B\Pi_B)C^{-1},
\label{eq:projection_parametrization}
\end{equation}
where $\Pi_A$ and $\Pi_B$ are Hermitian orthogonal
projections satisfying
\begin{equation}
\begin{aligned}
C:=\re(\Pi_A+\Pi_B)\succ0,\\
X=X^{\top},\\
X-A\succeq0,\qquad X-B\succeq0,\\
\rank(X-A)=n-\rank\Pi_A,\\
\rank(X-B)=n-\rank\Pi_B.
\end{aligned}
\label{eq-projectionconditions}
\end{equation}
Moreover, the projections $\Pi_A$ and $\Pi_B$
are uniquely determined by $X$ as the orthogonal
projections onto $\ker(X-A)$ and $\ker(X-B)$,
respectively.
\end{thm}

\begin{proof}
Suppose that $X$ is a minimal element of $\UR(A,B)$.
Let $\Pi_A$ and $\Pi_B$ be the orthogonal projections
onto $\ker(X-A)$ and $\ker(X-B)$, respectively.
It follows from Theorem \ref{thm-direct} that
\[
C=\re(\Pi_A+\Pi_B)\succ0.
\]
By the definition of $\Pi_A$ and $\Pi_B$, we have
\[
X\Pi_A=A\Pi_A,\qquad X\Pi_B=B\Pi_B.
\]
Since $X$ is real, we obtain
\[
X\re(\Pi_A+\Pi_B)=\re(A\Pi_A+B\Pi_B),
\]
which gives
\[
X=\re(A\Pi_A+B\Pi_B)C^{-1}.
\]
The remaining conditions follow directly from the
fact that $X$ is a real symmetric common majorant
of $A$ and $B$ and from the definitions of
$\Pi_A$ and $\Pi_B$.

Conversely, suppose that $X$ admits the above
representation and that the conditions \eqref{eq-projectionconditions}
are satisfied. We have
\[
\begin{aligned}
0&=\tr(CX)-\tr\re(A\Pi_A+B\Pi_B)\\
 &=\tr((X-A)\Pi_A)+\tr((X-B)\Pi_B).
\end{aligned}
\]
Since $X-A$, $X-B$, $\Pi_A$ and $\Pi_B$ are all
positive semidefinite, both terms on the right-hand
side are nonnegative. Thus,
\[
\tr((X-A)\Pi_A)=0,\qquad
\tr((X-B)\Pi_B)=0.
\]
Recall that for two positive semidefinite matrices
$M$ and $N$, $\tr(MN)=0$ implies $MN=0$. Hence,
\[
(X-A)\Pi_A=0,\qquad (X-B)\Pi_B=0,
\]
which implies that
\[
\ran\Pi_A\subseteq\ker(X-A),\qquad
\ran\Pi_B\subseteq\ker(X-B).
\]
Furthermore, by the two rank conditions, we obtain
\[
\ran\Pi_A=\ker(X-A),\qquad
\ran\Pi_B=\ker(X-B).
\]
Since $\re(\Pi_A+\Pi_B)\succ0$, it follows from
Theorem \ref{thm-direct} that $X$ is a minimal element of $\UR(A,B)$.
Moreover, the above equalities show that $\Pi_A$
and $\Pi_B$ are uniquely determined by $X$.
This completes the proof.
\end{proof}

The following result extends the weighted trace
characterization of minimal upper bounds of real
symmetric matrices in \cite{GS17:cdc} to the setting
considered here.
\begin{thm}\label{thm-weighted}
For every real symmetric matrix $C\succ0$,
the optimization problem
\begin{align} 
X(C)=\arg\min_{Y\in\UR(A,B)}\tr(CY) \label{eq-weight}
\end{align}
has a unique solution, which is a minimal element
of $\UR(A,B)$. Conversely, every minimal element
$X$ of $\UR(A,B)$ can be obtained in this way
by taking
\[
C=\re(\Pi_P+\Pi_Q),
\]
where $\Pi_P$ and $\Pi_Q$ are the orthogonal
projections onto $\ker(X-A)$ and $\ker(X-B)$,
respectively.
\end{thm}
\begin{proof}
The set $\UR(A,B)$ is nonempty, since $tI\in\UR(A,B)$
for sufficiently large $t$. Since $Y$ is real, $Y\succeq A$ implies $Y\succeq\re A$. With $c=\lambda_{\min}(C)>0$, we have
\begin{align*}
 \tr(CY)\geq\tr(C\re A)+c\tr(Y-\re A).
\end{align*}
Consequently, nonempty objective sublevel sets in $\UR(A,B)$ are compact, and a minimum is attained. Any minimizer is minimal, since subtracting a nonzero positive semidefinite matrix strictly decreases the objective.

Suppose $Y_1,Y_2$ are minimizers. Their mean $Z$ is also a minimizer and hence minimal. Positivity gives $\ker(Z-A)\subseteq\ker(Y_1-A)\cap\ker(Y_2-A)$; this follows by evaluating the quadratic forms of the two residuals on $\ker(Z-A)$. The same inclusion holds with $B$ in place of $A$. Thus $Y_1-Y_2$ vanishes on both null spaces and, since it is real, on their real and imaginary parts. By Theorem~\ref{thm-direct}, these span $\R^n$, so $Y_1=Y_2$.

Conversely, for a minimal $X$, take $C=\re(\Pi_P+\Pi_Q)\succ0$. For every feasible $Y$,
\begin{align*}
 \tr(C(Y-X))&=\tr(\Pi_P(Y-A))\\
 &\quad+\tr(\Pi_Q(Y-B))\geq0.
\end{align*}
Hence $X$ is the unique solution of \eqref{eq-weight}.
\end{proof}

\section{Construction}\label{section-general}
The weighted trace parametrization requires solving
an optimization problem. Unlike the rank-one update
scheme in \cite{HJPW26:arxiv,WW01:prl}, the following construction
uses parallel sums and allows higher-rank updates. For $X\in\UR(A,B)$ write $\mathcal M(X)=\ran(X-A)\cap\ran(X-B)\cap\R^n$. By \eqref{eq-parrange}, $(P:\bar{P}):(Q:\bar{Q})$ is real positive semidefinite, and its range is the complexification of $\mathcal M(X)$.

\begin{thm}
Let $G\in\Sn$ be fixed and satisfy $G\prec A$ and
$G\prec B$. For any $C\in\Sn$ satisfying $C\succ0$,
define
\begin{align}
t_C=\max\big\{&
\lambda_{\max}(C^{-1/2}(A-G)C^{-1/2}),\notag\\
&
\lambda_{\max}(C^{-1/2}(B-G)C^{-1/2})
\big\},
\label{eq-tC}\\
X_0&=G+t_CC.
\label{eq-X0}
\end{align}
For $j\geq0$, let
\[
P_j=X_j-A,\qquad Q_j=X_j-B,
\]
and
\[
Z_j=(P_j:\bar P_j):(Q_j:\bar Q_j).
\]
If $Z_j=0$, set $X_\ell=X_j$ for all $\ell\geq j$.
Otherwise, put
\begin{align}
a_j=\max\big\{&
\lambda_{\max}(Z_j^{1/2}P_j^\dagger Z_j^{1/2}),
\notag\\
&
\lambda_{\max}(Z_j^{1/2}Q_j^\dagger Z_j^{1/2})
\big\},
\label{eq-aj}\\
X_{j+1}&=X_j-a_j^{-1}Z_j.
\label{eq-update}
\end{align}
Then
\begin{align}
Z_{n-1}=0,
\end{align}
and
\begin{align}
\Min\UR(A,B)
=\{X_{n-1}(C):C\succ0,\ \tr C=1\}.
\end{align}
\end{thm}
\begin{proof}
By the definition of $t_C$, we have
\begin{align*}
G+tC\in\UR(A,B)
\quad\Longleftrightarrow\quad t\geq t_C.
\end{align*}
Thus $X_0\in\UR(A,B)$, and at least one of
$P_0$ and $Q_0$ is singular. It follows that
\[
\dim_{\R}\mathcal M(X_0)\leq n-1.
\]

Suppose that $Z_j\ne0$. Since
$\ran Z_j\subseteq\ran P_j\cap\ran Q_j$,
a congruence by $(P_j^\dagger)^{1/2}$ on $\ran P_j$
gives, for $s\geq0$,
\begin{align*}
&P_j-sZ_j\succeq0\\
&\quad\Longleftrightarrow\quad
s\lambda_{\max}
(Z_j^{1/2}P_j^\dagger Z_j^{1/2})\leq1.
\end{align*}
Here we use the equality of the nonzero spectra of
$M^*M$ and $MM^*$ for $M=(P_j^\dagger)^{1/2}Z_j^{1/2}$. A similar relation
holds for $Q_j$. Hence $a_j^{-1}$ is the largest $s$ for which
\[
P_j-sZ_j\succeq0,\qquad Q_j-sZ_j\succeq0.
\]
It follows that $X_{j+1}\in\UR(A,B)$ and that
at least one of the two residuals decreases in rank.

Suppose, for example, that
$\rank P_{j+1}<\rank P_j$.
Choose $u\in\ker P_{j+1}\setminus\ker P_j$.
Then
\[
P_ju=a_j^{-1}Z_ju\ne0.
\]
Since $Z_j$ is real symmetric and its range is
the complexification of $\mathcal M(X_j)$,
there exists a real vector $v\in\mathcal M(X_j)$
such that $u^*v\ne0$.
Thus $v\notin\ran P_{j+1}$.
On the other hand, since
\[
0\preceq P_{j+1}\preceq P_j,\qquad
0\preceq Q_{j+1}\preceq Q_j,
\]
we obtain
\[
\mathcal M(X_{j+1})
\subsetneq\mathcal M(X_j).
\]
The same argument applies if $Q_j$ decreases
in rank. Consequently,
\begin{align*}
\min\{j\geq0:Z_j=0\}
&\leq\dim_{\R}\mathcal M(X_0)\\
&\leq n-1.
\end{align*}
Therefore $Z_{n-1}=0$, and by
Theorem~\ref{thm-direct},
\[
X_{n-1}\in\Min\UR(A,B).
\]

Conversely, let $X\in\Min\UR(A,B)$ and take
$C=X-G\succ0$. Since $G+C=X\in\UR(A,B)$,
we have $t_C\leq1$. If $t_C<1$, then
$G+t_CC\in\UR(A,B)$ and
\[
X-(G+t_CC)=(1-t_C)C\succ0,
\]
contradicting the minimality of $X$.
Hence $t_C=1$, which gives
\[
X_0=X_1=\cdots=X_{n-1}=X.
\]
Finally, for any $\alpha>0$, we have
$t_{\alpha C}=\alpha^{-1}t_C$.
Thus replacing $C$ by $C/\tr C$ does not
change $X_0$ or the subsequent iterates.
This proves that
\[
\Min\UR(A,B)
=\{X_{n-1}(C):C\succ0,\ \tr C=1\}.
\]
\end{proof}

If the iteration is instead started from an arbitrary
$X_0\in\UR(A,B)$, the same argument yields a minimal common
majorant below $X_0$ in at most $\dim_{\R}\mathcal M(X_0)\leq n$
nontrivial updates.

\section{Application to Gaussian quantum information}\label{section-complex}
Consider a bipartite Gaussian system with $m_A$ and $m_B$ modes in the respective subsystems, where $m_A\geq1,m_B\geq1$ and $m=m_A+m_B$. Define
\begin{align}
 \Omega&=\Omega_A\oplus\Omega_B,\notag\\
 \widetilde\Omega&=\Omega_A\oplus(-\Omega_B),\notag\\
 \Omega_\sigma&=\bigoplus_{j=1}^{m_\sigma}
 \begin{bmatrix}0&1\\-1&0\end{bmatrix},\quad \sigma=A,B.
 \label{eq-omegas}
\end{align}
In the convention in which the covariance matrices of vacuum states correspond to identity matrices, a real symmetric matrix $V$ is a Gaussian covariance matrix if and only if $V+\ii\Omega\succeq0$. Under partial transposition with respect to subsystem $B$, the covariance matrix becomes $\Lambda V\Lambda^{\top}$, where
\[
\Lambda=I_{2m_A}\oplus\bigoplus_{j=1}^{m_B}\diag(1,-1).
\]
Since $\Lambda\Omega\Lambda^{\top}=\widetilde\Omega$, the Gaussian state has positive partial transpose (PPT) if and only if \cite{WW01:prl}
\begin{align}
 V+\ii\Omega\succeq0,\qquad V+\ii\widetilde\Omega\succeq0.
 \label{eq-ppt}
\end{align}
A covariance matrix is called minimally PPT if it is a minimal element of the set defined by \eqref{eq-ppt}, namely $\UR(-\ii\Omega,-\ii\widetilde\Omega)$. In this case, condition~3 of Theorem~\ref{thm-direct} recovers the null-space criterion of Werner and Wolf \cite{WW01:prl}. We now use the particular structure of $\Omega$ and $\widetilde\Omega$ to obtain a simpler condition and an explicit parametrization.

For a Gaussian covariance matrix $V$, since $V$ is real,
$V+\ii\Omega\succeq0$ implies $V-\ii\Omega\succeq0$, and hence $V\succeq0$. If $Vx=0$, positivity implies $(V\pm\ii\Omega)x=0$, so $\Omega x=0$ and $x=0$. Thus $V\succ0$.
Consider the Cayley transformation
\begin{align}
 H=(V-I)(V+I)^{-1},\quad V=(I+H)(I-H)^{-1}.
 \label{eq-cayley}
\end{align}
It maps $V\succ0$ bijectively onto $-I\prec H\prec I$. Since
$H=I-2(V+I)^{-1}$ and $V=2(I-H)^{-1}-I$, both maps preserve the matrix order.
For $J=\Omega$ or $\widetilde\Omega$, define
\[
 \Phi_J(H)=\tfrac12(H+J^{\top}HJ),
\]
and write $R=\Phi_\Omega(H)$ and $S=\Phi_{\widetilde\Omega}(H)$. Let $\mathcal K$ be the cone of real symmetric matrices $H$ for which $R,S\succeq0$.

\begin{thm}\label{thm-criterion}
A matrix $H\in\mathcal K$ is minimal in $\mathcal K$ if and only if
\begin{align}
 R:S=0.
\end{align}
In particular, a PPT covariance matrix $V$ is minimally PPT if and only if its Cayley transform $H$ satisfies this condition.
\end{thm}
\begin{proof}
For $V\succ0$, we first show that the inequalities \eqref{eq-ppt} are equivalent to $R,S\succeq0$. For either $J$, the matrix $P=(I-\ii J)/2$ is an orthogonal projection of rank $m$, with $\bar P=I-P$. Setting $M=\sqrt2(V+I)^{-1/2}P$, we have
\begin{align*}
 &(V+I)^{-1/2}(V+\ii J)(V+I)^{-1/2}\\
 &\qquad=I-MM^*,\\
 &M^*M=P(I-H)P=P-PHP.
\end{align*}
Since $MM^*$ and $M^*M$ have the same eigenvalues, $V+\ii J\succeq0$ if and only if $PHP\succeq0$. Moreover,
\[
 PHP+\bar P H\bar P=\Phi_J(H).
\]
The two summands have orthogonal ranges and are complex conjugates. Thus $V+\ii J\succeq0$ if and only if $\Phi_J(H)\succeq0$. The same identities give
\begin{align}\label{eq-cayley-nullity}
 \dim_{\C}\ker(V+\ii J)&=m-\rank(PHP)\notag\\
 &=m-\tfrac12\rank\Phi_J(H),
\end{align}
since the multiplicity of the eigenvalue $1$ of $M^*M$ equals the nullity of $PHP$ on $\ran P$.

The Cayley variables of PPT covariances are precisely the elements of $\mathcal K$ with $\norm H<1$, where $\norm\cdot$ is the operator norm. For such $H$, minimality in $\mathcal K$ is equivalent to minimality in this intersection: if $H-D\in\mathcal K$ with $D\succeq0$ nonzero, then by convexity $H-\epsilon D\in\mathcal K$ for $0\leq\epsilon\leq1$, and $\norm{H-\epsilon D}<1$ for sufficiently small $\epsilon>0$.

For any $H\in\mathcal K$, if $H-D\in\mathcal K$ with $D\succeq0$, then $R,S\succeq D/2$, because $\Phi_J(D)\succeq D/2$. Hence $\ran D\subseteq\ran R\cap\ran S$. Conversely, if this intersection is nonzero, it contains a nonzero real vector $v$ since $R,S$ are real. The commutation of $R$ with $\Omega$ and of $S$ with $\widetilde\Omega$ implies that $\Phi_\Omega(vv^{\top})$ and $\Phi_{\widetilde\Omega}(vv^{\top})$ have ranges contained in those of $R$ and $S$, respectively. Hence both positive semidefinite matrices can be subtracted, with a sufficiently small common coefficient $\epsilon>0$, from $R$ and $S$, respectively. Thus $H-\epsilon vv^{\top}\in\mathcal K$. Minimality in $\mathcal K$ is therefore equivalent to $\ran R\cap\ran S=\{0\}$, or $R:S=0$. Order preservation in \eqref{eq-cayley} completes the proof.
\end{proof}

To parametrize the minimally PPT covariance matrices, write the Cayley variable uniquely as
\begin{align}
 H=\begin{bmatrix}D_A+L_A&E+F\\E^{\top}+F^{\top}&D_B+L_B\end{bmatrix},\label{eq-blocks}
\end{align}
where $D_\sigma,L_\sigma$ are real symmetric and
\begin{align*}
 D_\sigma\Omega_\sigma&=\Omega_\sigma D_\sigma, &
 L_\sigma\Omega_\sigma&=-\Omega_\sigma L_\sigma,\\
 \Omega_AE&=E\Omega_B,&\Omega_AF&=-F\Omega_B.
\end{align*}
The decomposition is obtained by taking the half-sum and half-difference of each block and its image under $M\mapsto\Omega_\sigma^{\top}M\Omega_\sigma$ or $M\mapsto\Omega_A^{\top}M\Omega_B$. Consequently,
\[
 R=\begin{bmatrix}D_A&E\\E^{\top}&D_B\end{bmatrix},\quad
 S=\begin{bmatrix}D_A&F\\F^{\top}&D_B\end{bmatrix}.
\]
The fact that $R$ and $S$ have the same diagonal blocks allows us to obtain the following parametrization.

\begin{thm}\label{thm-explicit}
A real symmetric matrix $V$ is minimally PPT if
and only if it admits the representation
\begin{align}
V=(sI+G)(sI-G)^{-1},\qquad s=1+\norm G,
\label{eq-Vfree}
\end{align}
where
\begin{align}
G&=\begin{bmatrix}
L_A+K_AK_A^{\top}&C\\
C^{\top}&L_B+K_BK_B^{\top}
\end{bmatrix},\notag\\
C&=K_A(I+T)K_B^{\top}.
\label{eq-free}
\end{align}
Here $r$ is any nonnegative even integer with
$r\leq\min(m_A,m_B)$, and the real matrices
$K_\sigma\in\R^{2m_\sigma\times2r}$ and
$L_\sigma\in\mathbb S_{2m_\sigma}$ satisfy
\begin{align}
\rank K_\sigma&=2r,\notag\\
\Omega_\sigma K_\sigma&=K_\sigma\Omega_r,\notag\\
L_\sigma\Omega_\sigma&=-\Omega_\sigma L_\sigma,
\end{align}
where $\sigma=A,B$.
The real matrix $T$ is given by
\begin{align}
T&=\bigoplus_{j=1}^{r/2}T_{\theta_j},
\qquad 0<\theta_j\leq\pi,\notag\\
T_\theta&=\begin{bmatrix}0&e^{\theta J_0}Z_0\\Z_0&0\end{bmatrix},
\label{eq-angle}
\end{align}
where
\[
J_0=\begin{bmatrix}0&1\\-1&0\end{bmatrix},\qquad
Z_0=\diag(1,-1),\qquad
\Omega_r=\bigoplus_{j=1}^r J_0.
\]
For $r=0$, take $G=L_A\oplus L_B$.
\end{thm}

\begin{proof}
We first determine the minimal elements of $\mathcal K$.
All spaces, ranges and kernels in this proof are over $\R$.
By \eqref{eq-blocks}, let $a=\rank D_A$, $b=\rank D_B$, and
$\mathcal S_\sigma=\ran_{\R}D_\sigma$.
Since $R,S\succeq0$, their ranges are contained
in $\mathcal S_A\oplus\mathcal S_B$, and their ranks
are at least $\max(a,b)$.
If $H$ is minimal, it follows from
Theorem~\ref{thm-criterion} that
$\ran R\cap\ran S=\{0\}$, and hence
\[
2\max(a,b)\leq\rank R+\rank S\leq a+b.
\]
Consequently,
\[
\rank D_A=\rank D_B=\rank R=\rank S=2r,
\]
where $2r$ is the common real dimension of
$\mathcal S_A$ and $\mathcal S_B$. These spaces are
$\Omega_\sigma$-invariant, so their dimensions are even and
$r\leq\min(m_A,m_B)$.
For $r=0$, we have $R=S=0$, and thus
$H=L_A\oplus L_B$.

Suppose now that $r>0$. A congruence by
$D_A^{-1/2}\oplus D_B^{-1/2}$ on
$\mathcal S_A\oplus\mathcal S_B$, with the inverses
taken on the respective ranges, transforms
$R$ and $S$ into
\[
\begin{bmatrix}I&U\\U^{\top}&I\end{bmatrix},
\qquad
\begin{bmatrix}I&W\\W^{\top}&I\end{bmatrix},
\]
respectively. Since both matrices have rank
$2r$, their Schur complements vanish, giving
\[
U^{\top}U=W^{\top}W=I.
\]
Since $D_\sigma$ commutes with $\Omega_\sigma$,
the relations following \eqref{eq-blocks} give
\[
\Omega_AU=U\Omega_B,\qquad \Omega_AW=-W\Omega_B
\]
on the respective ranges. The two normalized matrices
have ranges $\{(Uy,y):y\in\mathcal S_B\}$ and
$\{(Wy,y):y\in\mathcal S_B\}$, respectively.
Hence $\ker(U-W)=\{0\}$. Put $T_0=U^{\top}W$ and
$J_B=\Omega_B|_{\mathcal S_B}$. Then
\[
T_0^{\top}T_0=I,\quad T_0J_B=-J_BT_0,\quad
\ker(I-T_0)=\{0\},
\]
and
\begin{align*}
E&=D_A^{1/2}UD_B^{1/2},\\
F&=D_A^{1/2}UT_0D_B^{1/2}.
\end{align*}

We next determine the real orthogonal form of $T_0$,
which is related to Wigner's normal form of
antiunitary operators \cite{W60:jmp}. 
Let $Q_0=T_0^2$. Then $Q_0$ is orthogonal and commutes
with $J_B$ and $T_0$. Moreover, $\ker(I-Q_0)=\{0\}$:
if $Q_0x=x$ for $x\ne0$, either $x+T_0x$ or
$J_B(x-T_0x)$ is a nonzero fixed vector of $T_0$.
Define the real symmetric matrices
\[
A_0=\tfrac12(Q_0+Q_0^{\top}),\qquad
B_0=-\tfrac12 J_B(Q_0-Q_0^{\top}).
\]
They commute with each other and with $J_B$, and satisfy
\[
Q_0=A_0+J_BB_0,\qquad A_0^2+B_0^2=I.
\]
Also, $T_0$ commutes with $A_0$ and anticommutes with $B_0$.
By simultaneous orthogonal diagonalization, choose a unit
common eigenvector $e$ with eigenvalues $c,d$ of $A_0,B_0$,
respectively. We may take $d\geq0$, replacing $e$ by $T_0e$
if necessary. Since $c^2+d^2=1$ and $Q_0$ has no fixed vector,
$c=\cos\theta$ and $d=\sin\theta$ for some $0<\theta\leq\pi$.

Put $f=T_0e$. If $d>0$, the planes spanned by $e,J_Be$
and $f,J_Bf$ are orthogonal, since they belong to distinct
eigenspaces of $B_0$. If $d=0$, then $c=-1$; on the common
eigenspace for $(c,d)=(-1,0)$, both $T_0$ and $J_BT_0$
are skew-symmetric, so $f$ is orthogonal to $e$ and $J_Be$.
Thus $(e,-J_Be,f,-J_Bf)$ is an orthonormal basis of a
four-dimensional subspace invariant under $J_B$ and $T_0$.
Since $T_0f=Q_0e=ce+dJ_Be$, the matrices of $J_B$ and $T_0$
in this basis are $J_0\oplus J_0$ and $T_\theta$ in
\eqref{eq-angle}, respectively. The orthogonal complement
is again invariant under both operators. Repeating the
argument gives $2r$ divisible by four, so $r$ is even, and
an orthogonal isomorphism $O:\R^{2r}\to\mathcal S_B$ with
\[
J_BO=O\Omega_r,\qquad T_0=OTO^{\top},
\]
where $T$ is given by \eqref{eq-angle}.

Let
\[
K_A=D_A^{1/2}UO,\qquad
K_B=D_B^{1/2}O.
\]
Then $\rank K_\sigma=2r$ and
$\Omega_\sigma K_\sigma=K_\sigma\Omega_r$. Moreover,
\begin{align*}
D_A&=K_AK_A^{\top},\qquad
D_B=K_BK_B^{\top},\\
E&=K_AK_B^{\top},\\
F&=K_ATK_B^{\top}.
\end{align*}
In particular,
\[
E+F=K_A(I+T)K_B^{\top}.
\]
Hence every minimal element of $\mathcal K$
has the form \eqref{eq-free}.

Conversely, let $G$ be given by \eqref{eq-free}.
By construction, $G$ is real symmetric. For $r>0$,
\eqref{eq-angle} gives $TT^{\top}=I$ and
$T\Omega_r=-\Omega_r T$. Using these identities and
$\Omega_\sigma K_\sigma=K_\sigma\Omega_r$, we obtain
\begin{align*}
\Phi_\Omega(G)
&=\begin{bmatrix}
K_A\\K_B
\end{bmatrix}
\begin{bmatrix}
K_A\\K_B
\end{bmatrix}^{\top},\\
\Phi_{\widetilde\Omega}(G)
&=\begin{bmatrix}
K_AT\\K_B
\end{bmatrix}
\begin{bmatrix}
K_AT\\K_B
\end{bmatrix}^{\top}.
\end{align*}
Thus $G\in\mathcal K$.
To show its minimality, suppose that
\[
\begin{bmatrix}K_Ax\\K_Bx\end{bmatrix}
=
\begin{bmatrix}K_ATy\\K_By\end{bmatrix}.
\]
Since $K_A$ and $K_B$ have full column rank,
we obtain
\[
x=y,\qquad x=Ty.
\]
However, each block in \eqref{eq-angle}
satisfies
\[
T_\theta^2=
\diag(e^{\theta J_0},e^{-\theta J_0}),
\]
and neither diagonal block has eigenvalue $1$ for
$0<\theta\leq\pi$. Thus $\ker(I-T)=\{0\}$. Consequently,
$x=y=0$, and hence
\[
\ran\Phi_\Omega(G)
\cap\ran\Phi_{\widetilde\Omega}(G)=\{0\}.
\]
It follows from Theorem~\ref{thm-criterion}
that $G$ is minimal in $\mathcal K$.
The case $r=0$ follows directly from
$\Phi_\Omega(G)=\Phi_{\widetilde\Omega}(G)=0$.

Finally, since positive scaling preserves
minimality in $\mathcal K$, the transformations
\[
H=\frac{G}{1+\norm G},\qquad
G=\frac{H}{1-\norm H}
\]
give a bijection between the minimal elements
of $\mathcal K$ and those satisfying
$\norm H<1$. Applying the inverse Cayley
transformation yields \eqref{eq-Vfree}.
\end{proof}

The above parametrization also gives a restriction
on the symplectic spectra of minimally PPT
covariance matrices.

\begin{coro}\label{c:rank}
Let $V$ be a minimally PPT covariance matrix.
Then both $V$ and its partial transpose have
exactly $r$ symplectic eigenvalues greater than
one, counted with multiplicity, where $r$ is
the even integer in Theorem~\ref{thm-explicit}.
Moreover,
\begin{align}
\dim_{\C}\ker(V+\ii\Omega)
&=\dim_{\C}\ker(V+\ii\widetilde\Omega)\notag\\
&=m-r.
\end{align}
\end{coro}

\begin{proof}
By the proof of Theorem~\ref{thm-explicit} and
$H=G/s$, we have $\rank R=\rank S=2r$. It follows from
\eqref{eq-cayley-nullity} that
\[
\dim_{\C}\ker(V+\ii\Omega)
=\dim_{\C}\ker(V+\ii\widetilde\Omega)=m-r.
\]

By Williamson's theorem \cite{W36:ajm},
for a Gaussian covariance matrix $W$,
there exists a symplectic matrix $S_W$ such that
\[
S_W(W+\ii\Omega)S_W^{\top}
=\bigoplus_{j=1}^m
\begin{bmatrix}
\nu_j&\ii\\
-\ii&\nu_j
\end{bmatrix},
\]
where $\nu_j\geq1$ are the symplectic eigenvalues
of $W$. Each block has eigenvalues $\nu_j\pm1$.
Hence
\[
\dim_{\C}\ker(W+\ii\Omega)
=\#\{j:\nu_j=1\}.
\]
Since
\[
\Lambda(V+\ii\widetilde\Omega)\Lambda^{\top}
=\Lambda V\Lambda^{\top}+\ii\Omega,
\]
the two matrices have the same nullity. Applying the above
relation to $V$ and $\Lambda V\Lambda^{\top}$ gives the result.
\end{proof}

\section*{Data Availability}
Data sharing not applicable – no new data generated

\section*{Declaration of AI Use}
Generative AI tools were used to assist with manuscript
editing and the checking of mathematical arguments.
The author takes full responsibility for the content
of this article.

\end{document}